\documentclass[a4paper,11pt]{article}

\usepackage[T1]{fontenc}
\usepackage[english]{babel}
\usepackage[
  top=25mm, bottom=25mm,
  left=27mm, right=27mm,
  headheight=16pt
]{geometry}
\usepackage{amsmath}
\usepackage{lmodern}
\usepackage{microtype}
\usepackage{enumitem}
\usepackage{fancyhdr}
\usepackage{graphicx,booktabs,array,pifont,needspace}
\usepackage{tikz}
\usetikzlibrary{arrows.meta}
\usepackage{hyperref}

\hypersetup{
  pdftitle={Foundations of Quantum Card-Based Protocols},
  pdfauthor={Yuji Hashimoto},
  pdflang={en},
  pdfsubject={Card-based protocols for single-qubit circuits with classical inputs},
  pdfkeywords={quantum card-based protocols, card-based cryptography,
               secure computation, measurement, single-qubit circuits,
               random bisection cut},
  hidelinks
}

\setlist[enumerate]{leftmargin=2.2em,itemsep=0.25em,topsep=0.4em}
\numberwithin{equation}{section}

\newcommand{\ket}[1]{\lvert #1\rangle}
\newcommand{\ii}{i}
\newcommand{\xinput}{\boldsymbol{x}}
\newcommand{\lhs}{\mathrm{L}}
\newcommand{\rhs}{\mathrm{R}}

\newcommand{\pcard}[1]{\mbox{\fboxsep=0pt \fboxrule=.45pt
  \fbox{\makebox[15pt]{\rule[-6.4pt]{0pt}{20.4pt}#1}}\kern1.1pt}}

\newcommand{\suitmark}[2]{\mbox{\pdfliteral
  direct{/Span << /ActualText <FEFF#1> >> BDC}\ding{#2}\pdfliteral direct{EMC}}}

\newcommand{\clubmark}{\suitmark{2663}{168}}
\newcommand{\heartmark}{\suitmark{2665}{170}}
\newcommand{\clubheart}{\mbox{\clubmark\heartmark}}
\newcommand{\heartclub}{\mbox{\heartmark\clubmark}}

\newcommand{\BC}{\pcard{\fontsize{12}{12}\selectfont\clubmark}}
\newcommand{\RC}{\pcard{\fontsize{12}{12}\selectfont\heartmark}}
\newcommand{\unk}{\pcard{\small\bfseries ?}}

\newcommand{\fc}[1]{\mbox{\vbox{\offinterlineskip
  \hbox to 17.1pt{\hfil{\scriptsize$#1$}\hfil}
  \kern1.7pt
  \hbox{\unk}}}}

\newcommand{\cardcommit}[1]{\underbrace{\unk\unk}_{#1}}
\newcommand{\wz}{\BC\RC}
\newcommand{\wo}{\RC\BC}
\newcommand{\csplit}{\kern3pt\mbox{\rule[-7pt]{.8pt}{22pt}}\kern4pt}
\newcommand{\gap}{\kern6pt}

\newcommand{\CardPerm}[5]{
  \begin{tikzpicture}[
    baseline=(current bounding box.center), x=20pt, y=1pt,
    every node/.style={inner sep=0pt, outer sep=0pt},
    slot/.style={font=\scriptsize},
    flow/.style={
      -{Stealth[length=4.1pt, width=3.5pt]},
      line width=.67pt, line cap=round, rounded corners=1.8pt,
      preaction={draw=white, line width=2.6pt}
    }
  ]
    \def\low{-24-#1}
    \def\dividergap{0.40}
    \def\upperdivider{#3}
    \def\lowerdivider{#4}
    \foreach \sfrom/\sto/\sname/\sface in {#2}{
      \let\frompos\sfrom
      \let\topos\sto
      \ifdefined\pairgap
        \ifnum\sfrom>2\relax
          \pgfmathsetmacro{\frompos}{\sfrom+\pairgap}
        \fi
        \ifnum\sto>2\relax
          \pgfmathsetmacro{\topos}{\sto+\pairgap}
        \fi
      \fi
      \ifx\upperdivider\empty\else
        \pgfmathsetmacro{\frompos}{\frompos+(\sfrom>#3 ? 0.5 : -0.5)*\dividergap}
      \fi
      \ifx\lowerdivider\empty\else
        \pgfmathsetmacro{\topos}{\topos+(\sto>#4 ? 0.5 : -0.5)*\dividergap}
      \fi
      \node at (\frompos,0)    {\sface\kern-1.1pt};
      \node at (\topos,{\low}) {\sface\kern-1.1pt};
      \node[slot] at (\frompos,17.1)      {\strut$\sname$};
      \node[slot] at (\topos,{\low-17.1}) {\strut$\sname$};
      \ifnum\sfrom=\sto\relax
        \draw[flow,line width=.5pt] (\frompos,-12) -- (\topos,{\low+12});
      \else
        \draw[flow] (\frompos,-12) -- (\frompos,-15)
          -- (\topos,{\low+18}) -- (\topos,{\low+12});
      \fi
    }
    \foreach \partat in {#3}{
      \draw[line width=1.05pt,black]
        ({\partat+.5},11) -- ({\partat+.5},-11);
    }
    \foreach \partat in {#4}{
      \draw[line width=1.05pt,black]
        ({\partat+.5},{\low+11}) -- ({\partat+.5},{\low-11});
    }
    #5
  \end{tikzpicture}}

\newcommand{\GateRoute}[3]{
  \begingroup
    \def\gateletter{#1}
    \def\gateH{H}
    \def\gatefour##1##2##3##4##5##6{
      \ifx\gateletter\gateH
        \underbrace{\fc{q_{##1}}}_{##5}\gap
        \underbrace{\fc{q_{##2}}}_{##6}\quad
        \underbrace{\fc{q_{##3}}\,\fc{q_{##4}}}_{\text{fixed}}
      \else
        \underbrace{\fc{q_{##1}}\,\fc{q_{##2}}}_{##5}\quad
        \underbrace{\fc{q_{##3}}\,\fc{q_{##4}}}_{##6}
      \fi
    }
    \gatefour#2{A}{B}\quad
    \xrightarrow{\quad c=1\quad}\quad
    \gatefour#3{B}{A}
  \endgroup
}

\newcommand{\GatePath}[5]{
  \begin{tikzpicture}[
    x=1pt, y=1pt, baseline=(current bounding box.center),
    every node/.style={inner sep=0pt, outer sep=0pt},
    move/.style={
      -{Stealth[length=3.6pt, width=3.1pt]},
      line width=.65pt, rounded corners=1.1pt, line cap=round,
      preaction={draw=white, line width=2.4pt}
    }
  ]
    \def\pathrow##1##2##3##4##5{
      \foreach \whichcard/\xpos in {##2/0,##3/22,##4/54,##5/76}{
        \node (r##1q\whichcard) at (\xpos,{-53*##1}) {\fc{q_{\whichcard}}};
      }}
    \node[font=\small] at (38,27) {$c=#1$};
    \pathrow{0}#2
    \pathrow{1}#3
    \pathrow{2}#4
    \pathrow{3}#5
    \foreach \row/\nextrow in {0/1,1/2,2/3}{
      \foreach \k in {1,2,3,4}{
        \pgfextractx{\dimen0}{\pgfpointanchor{r\row q\k}{center}}
        \pgfextractx{\dimen2}{\pgfpointanchor{r\nextrow q\k}{center}}
        \ifdim\dimen0=\dimen2\relax
          \draw[move,line width=.5pt]
            ([yshift=-1pt]r\row q\k.south)
            -- ([yshift=1pt]r\nextrow q\k.north);
        \else
          \draw[move]
            ([yshift=-1pt]r\row q\k.south)
            -- ([yshift=-3pt]r\row q\k.south)
            -- ([yshift=4pt]r\nextrow q\k.north)
            -- ([yshift=1pt]r\nextrow q\k.north);
        \fi
      }
    }
    \foreach \row in {1,2}{
      \draw[black,line width=.85pt] (38,{-53*\row+6}) -- (38,{-53*\row-15});
    }
  \end{tikzpicture}}

\newcommand{\GateStages}{
  \begin{tikzpicture}[
    x=1pt, y=1pt, baseline=(current bounding box.center),
    every node/.style={inner sep=0pt, outer sep=0pt, font=\small}
  ]
    \node at (0,27)   {\phantom{$c=0$}};
    \node at (0,-4)   {Initial arrangement};
    \node at (0,-57)  {Swap positions 3 and 4};
    \node at (0,-110) {Perform an oblivious exchange};
    \node at (0,-163) {Swap positions 3 and 4};
    \path (0,-174.5);
  \end{tikzpicture}}

\newcommand{\CardStep}[2]{\par\medskip\noindent
  \begin{minipage}{.555\linewidth}#1\end{minipage}\hfill
  \begin{minipage}{.424\linewidth}\centering#2\end{minipage}\par
}

\newcommand{\OutputGroups}[1]{
  \foreach \midpoint/\pairlabel in {#1}{
    \draw[black,line width=.55pt]
      ({\midpoint-.85},{\low-23}) -- ({\midpoint-.85},{\low-26})
      -- ({\midpoint+.85},{\low-26}) -- ({\midpoint+.85},{\low-23});
    \node[font=\small] at (\midpoint,{\low-35}) {$\pairlabel$};}}

\newcommand{\MapBlock}[2]{\begin{tabular}{@{}c@{}}\small #1\\[3pt]#2\end{tabular}}

\newcommand{\doi}[1]{\mbox{\href{https://doi.org/#1}{\nolinkurl{doi:#1}}}}

\title{\vspace{-1.2cm}\textbf{\boldmath Foundations of Quantum Card-Based Protocols}}

\author{\parbox{\dimexpr\textwidth-2\tabcolsep\relax}{\centering
  {\large Yuji Hashimoto\textsuperscript{123}}\\[0.6em]
  \normalsize
  \textsuperscript{1} School of Science and Engineering,
    Tokyo Denki University, Japan\\
  \href{mailto:y.hashimoto@mail.dendai.ac.jp}
    {\texttt{(y.hashimoto@mail.dendai.ac.jp)}}\\[0.25em]
  \textsuperscript{2} Institute of Mathematics for Industry (IMI),
    Kyushu University, Japan\\[0.25em]
  \textsuperscript{3} Cyber Physical Security Research Institute (CPSEC),\\
  National Institute of Advanced Industrial Science and Technology (AIST), Japan
}}

\date{December 18, 2026}

\begin{document}

\maketitle

\begin{abstract}
  In card-based cryptography, parties jointly compute a function
  using physical cards while keeping their inputs secret.
  We construct card-based protocols for a class of single-qubit circuits
  with classical inputs.
  The qubit starts in $\ket0$.
  The gate set is $\{X,Z,H\}$.
  Each gate is either unconditional or controlled by a classical input bit.
  We encode each of the four possible states with two pairs of cards.
  We implement the gates by permuting the cards.
  We also simulate a measurement in the computational basis.
  The protocol outputs two face-down cards that form a commitment to a bit.
  This bit has the same distribution as the measurement outcome.
\end{abstract}

\section{Introduction}

In a card-based protocol, the parties perform a secure computation
using a deck of cards~\cite{boer}.
A club (\clubmark) and a heart (\heartmark) with identical backs
suffice to encode one bit.
Their order determines the bit.
\[
  \wz\, = 0,\qquad \wo\, = 1.
\]
We call these two cards a \emph{pair}.
A face-down pair encoding a bit $b$ is called a \emph{commitment} to $b$.

Mizuki and Sone~\cite{ms} proposed card-based protocols for AND and XOR
that keep both inputs secret.
An output commitment can serve as input to another protocol
without revealing the committed bit.
If several gates need the same output, we use a copy protocol.
We can thus evaluate a Boolean circuit gate by gate,
passing output commitments to subsequent gates as inputs.

We extend this gate-by-gate approach to a class of single-qubit circuits.
To simulate the gates with cards, we must encode intermediate quantum states.
Consider two states that differ only in relative phase.
Measuring either state in the computational basis
gives the same outcome distribution.
After we apply the same gate to both states, however,
their outcome distributions may differ.
Our encoding must therefore distinguish these states.
To use the measurement outcome in a later computation,
we need a commitment to a bit.
The bit must follow the outcome distribution
determined by the state just before measurement.

Cosentino et al.~\cite{cosq} studied the computational power
of a single-qubit model with classical inputs.
Kawachi and Nishikubo~\cite{kawachi} used single-qubit algorithms
for secure computation.
For the circuits in Section~\ref{sec:quantum}, we simulate each gate
and the measurement using a two-colored deck.
We call the resulting protocols \emph{quantum card-based protocols}.
Our main contributions are twofold.
\begin{enumerate}
  \item We encode each of the four possible states
    using two pairs of cards.
    We show how to apply the permutation for each gate
    conditionally without revealing the control bit.

  \item Given the two commitments encoding a state,
    we simulate a measurement in the computational basis.
    We output a commitment to a bit with the same distribution
    as the measurement outcome.
    Our proposed protocol preserves all input commitments.
\end{enumerate}

\section{Preliminaries}

\subsection{Card-based protocols}

Each card in our two-colored deck bears
either a club (\clubmark) or a heart (\heartmark).
All cards have identical backs (\unk) and are indistinguishable when face down.
We use one card of each color to encode a bit.
We write $[b]$ for a commitment to $b$.
\[
  \wz\, = 0,\qquad \wo\, = 1,\qquad
  \cardcommit b\, = [b],\qquad
  \cardcommit a\gap\cardcommit b\, = [a][b].
\]
For bits $a$ and $b$, we denote their XOR by $a\oplus b$ and their AND by $ab$.

A protocol is in \emph{committed format} if it outputs a commitment to the result.
Let $f\colon\{0,1\}^n\to\{0,1\}$ be a Boolean function,
and let $\xinput=(x_1,\ldots,x_n)$ be the input.
A committed-format protocol that computes $f$
and preserves all inputs implements the following transformation.
\[
  [x_1]\cdots[x_n] \quad\longrightarrow\quad [x_1]\cdots[x_n]\,[f(\xinput)].
\]
Preserving the inputs means returning a commitment to each input bit.

We permute, turn over, and shuffle cards~\cite{formal,model}.
Let $Q=(q_1,\ldots,q_L)$ be a sequence of cards.
A permutation $\pi$ moves the card in position $i$ to position $\pi(i)$.
Thus $\pi(Q)=(q_{\pi^{-1}(1)},\ldots,q_{\pi^{-1}(L)})$.
We write $(i\,j)$ for the transposition that swaps the cards
in positions $i$ and $j$.

The only shuffle we use is the \emph{random bisection cut} (RBC)~\cite{ueda}.
Form two piles $A$ and $B$ with the same number of face-down cards.
An RBC swaps the piles with probability $1/2$
and preserves the order within each pile.
\[
  \operatorname{RBC}(A,B) =
  \begin{cases}
    (A,B) & (r=0), \\
    (B,A) & (r=1).
  \end{cases}
\]
For each RBC, $r$ is uniformly distributed over $\{0,1\}$.
It is independent of the inputs and of the random bits used in all previous RBCs.
We assume that no party can track the piles or determine from the shuffle
whether they were swapped.

\subsection{Quantum gates and measurement}
\label{sec:quantum}

The computational basis states of a single qubit are
\[
  \ket0 = \begin{pmatrix}1\\0\end{pmatrix},\qquad
  \ket1 = \begin{pmatrix}0\\1\end{pmatrix}.
\]
\Needspace{6\baselineskip}
A pure single-qubit state has the form
\[
  \ket{\psi} = \alpha\ket0+\beta\ket1,\qquad
  |\alpha|^2+|\beta|^2 = 1,
\]
where $\alpha$ and $\beta$ are complex amplitudes.
Let $\ii$ denote the imaginary unit.
For any real $\theta$, the vectors $\ket{\psi}$
and $e^{\ii\theta}\ket{\psi}$ represent the same state.
Throughout this paper, we identify state vectors
that differ only by a \emph{global phase}.
When both amplitudes are nonzero, the difference between their phases
is the \emph{relative phase}.
We also use the states
\[
  \ket+ = \frac{\ket0+\ket1}{\sqrt2},\qquad
  \ket- = \frac{\ket0-\ket1}{\sqrt2}.
\]

We use the Pauli gates $X$ and $Z$ and the Hadamard gate $H$.
\begin{equation}
  X = \begin{pmatrix}
        0 & 1 \\
        1 & 0
      \end{pmatrix},\quad
  Z = \begin{pmatrix}
        1 &  0 \\
        0 & -1
      \end{pmatrix},\quad
  H = \frac{1}{\sqrt2}
      \begin{pmatrix}
        1 &  1 \\
        1 & -1
      \end{pmatrix}.
  \label{eq:gates}
\end{equation}
Applying a gate $G$ to $\ket{\psi}$ gives $G\ket{\psi}$.
The table below shows how the gates in~\eqref{eq:gates} act
on the four states, up to global phase.
For example, $X\ket-=-\ket-$ and $Z\ket1=-\ket1$.
We omit these minus signs in the table.
\[
  \begin{array}{c@{\qquad}cccc}
    \toprule
    \ket{\psi}  & \ket0 & \ket1 & \ket+ & \ket- \\
    \midrule
    X\ket{\psi} & \ket1 & \ket0 & \ket+ & \ket- \\
    Z\ket{\psi} & \ket0 & \ket1 & \ket- & \ket+ \\
    H\ket{\psi} & \ket+ & \ket- & \ket0 & \ket1 \\
    \bottomrule
  \end{array}
\]

Let $M$ be the outcome of measuring
$\ket{\psi}=\alpha\ket0+\beta\ket1$ in the computational basis.
Then
\[
  \Pr\nolimits_{\ket{\psi}}[M = 0] = |\alpha|^2,\qquad
  \Pr\nolimits_{\ket{\psi}}[M = 1] = |\beta|^2.
\]
For either $\ket+$ or $\ket-$, the two outcomes are equally likely.

Let $\xinput=(x_1,\ldots,x_n)\in\{0,1\}^n$ be the secret classical input.
The circuit acts on a single qubit initialized to $\ket0$.
It applies a finite sequence of gates $A_1,\ldots,A_\ell$ in order.
It then measures the qubit once in the computational basis.
Each $A_j$ has one of the following forms, where $G\in\{X,Z,H\}$.
\begin{itemize}
  \item \emph{Unconditional gate} ($A_j=G$).
    Apply $G$ for every input.

  \item \emph{Input-controlled gate} ($A_j=G^{x_i}$).
    Apply $G$ if $x_i=1$ and do nothing if $x_i=0$.
\end{itemize}
The circuit description is public and fixed in advance.

\section{Quantum Card-Based Protocols}

We now simulate the circuits of Section~\ref{sec:quantum} with cards.
For each input bit $x_i$, its owner places a commitment $[x_i]$
on the table without revealing $x_i$.
All subsequent operations are performed in the presence of all parties.

\subsection{Encoding quantum states with cards}
\label{sec:representation}

We use two pairs of cards to encode each state $\ket{\psi}$.
We denote the resulting card sequence by $E(\ket{\psi})$.
To simulate a measurement in the computational basis,
we return one of the two pairs.
We choose the pair uniformly at random.

\Needspace{12\baselineskip}
For $b\in\{0,1\}$, measuring $\ket b$ in the computational basis
yields $b$ with probability $1$.
Both pairs must therefore encode $b$.
Thus, we have
\[
  E(\ket0) = [0][0],\qquad
  E(\ket1) = [1][1].
\]

For both $\ket+$ and $\ket-$, the two outcomes are equally likely.
Thus, one pair must encode 0 and the other must encode 1.
We choose the order of the pairs so that
swapping the two cards in the left pair implements $H$.
Since $H\ket0=\ket+$ and $H\ket1=\ket-$, we obtain
\[
  E(\ket+) = [1][0],\qquad
  E(\ket-) = [0][1].
\]

Table~\ref{tab:codes} lists the four encodings
and the corresponding outcome probabilities in the computational basis.

\begin{table}[!ht]
  \centering
  \caption{Card encodings and measurement probabilities
           in the computational basis}
  \label{tab:codes}
  \vspace{5pt}
  \setlength{\tabcolsep}{7pt}
  \begin{tabular}{@{}ccccc@{}}
    \toprule
    State $\ket{\psi}$ & Card faces & Sequence $E(\ket{\psi})$
      & $\Pr[M=0]$ & $\Pr[M=1]$ \\
    \midrule
    $\ket0$ & \wz\gap\wz & $[0][0]$ & 1     & 0     \\[6pt]
    $\ket1$ & \wo\gap\wo & $[1][1]$ & 0     & 1     \\[6pt]
    $\ket+$ & \wo\gap\wz & $[1][0]$ & $1/2$ & $1/2$ \\[6pt]
    $\ket-$ & \wz\gap\wo & $[0][1]$ & $1/2$ & $1/2$ \\[2pt]
    \bottomrule
  \end{tabular}
\end{table}
The cards shown in Table~\ref{tab:codes} remain face down during the protocol.
Each of the four states has a unique representation $H^a\ket b$
with $a,b\in\{0,1\}$.
The encoding in Table~\ref{tab:codes} thus takes the form
\begin{equation}
  E(H^a\ket b) = [a\oplus b][b].
\end{equation}

\subsection{Implementing quantum gates}

For each gate $G$, we seek a fixed permutation $\pi_G$ of the four card positions.
We require
\begin{equation}
  E(G\ket{\psi}) = \pi_G\bigl(E(\ket{\psi})\bigr)
  \label{eq:gate}
\end{equation}
for all four states.
The parties can thus apply $G$ without knowing the encoded state.
Write $E(\ket{\psi})=[u][v]$.

The Hadamard gate $H$ interchanges $\ket0$ with $\ket+$ and $\ket1$ with $\ket-$.
Table~\ref{tab:codes} gives the corresponding changes in the card sequences.
\[
  \begin{aligned}[c]
    [0][0] &\longmapsto [1][0],\quad & [1][1] &\longmapsto [0][1], \\[0pt]
    [1][0] &\longmapsto [0][0],\quad & [0][1] &\longmapsto [1][1]
  \end{aligned}
\]
The Pauli $Z$ gate fixes $\ket0$ and $\ket1$ and interchanges $\ket+$ and $\ket-$.
\[
  \begin{aligned}[c]
    [0][0] &\longmapsto [0][0],\quad & [1][1] &\longmapsto [1][1], \\[0pt]
    [1][0] &\longmapsto [0][1],\quad & [0][1] &\longmapsto [1][0]
  \end{aligned}
\]
The Pauli $X$ gate interchanges $\ket0$ and $\ket1$ and fixes $\ket+$ and $\ket-$.
\[
  \begin{aligned}[c]
    [0][0] &\longmapsto [1][1],\quad & [1][1] &\longmapsto [0][0], \\[0pt]
    [1][0] &\longmapsto [1][0],\quad & [0][1] &\longmapsto [0][1]
  \end{aligned}
\]
\Needspace{10\baselineskip}
For each gate, the same permutation works for all four states.
To implement $H$, we swap the cards in the left pair.
For $Z$, we swap the two pairs.
For $X$, we reverse the order of the four cards.
Table~\ref{tab:perms} summarizes these permutations.

\begin{table}[!ht]
  \centering
  \caption{Card permutations for the three quantum gates}
  \label{tab:perms}
  \vspace{5pt}
  \setlength{\tabcolsep}{7pt}
  \begin{tabular}{@{}cccl@{}}
    \toprule
    $G$ & $\pi_G([u][v])$        & $\pi_G$        & Operation \\
    \midrule
    $H$ & $[u\oplus1][v]$        & $(1\,2)$
        & Swap the two cards in the left pair \\[2pt]
    $Z$ & $[v][u]$               & $(1\,3)(2\,4)$
        & Swap the two pairs \\[2pt]
    $X$ & $[v\oplus1][u\oplus1]$ & $(1\,4)(2\,3)$
        & Reverse the order of the four cards \\
    \bottomrule
  \end{tabular}
\end{table}

In the diagrams below, $q_i$ denotes the card initially in position $i$,
counting from the left.
Each arrow shows where that card moves.
\[
  \def\pairgap{0.30}
  \begin{array}{c@{\qquad\quad}c@{\qquad\quad}c}
    H & Z & X \\[4pt]
    \CardPerm{32}{
      1/2/q_1/\unk, 2/1/q_2/\unk,
      3/3/q_3/\unk, 4/4/q_4/\unk
    }{}{}{}
    &
    \CardPerm{32}{
      1/3/q_1/\unk, 2/4/q_2/\unk,
      3/1/q_3/\unk, 4/2/q_4/\unk
    }{}{}{}
    &
    \CardPerm{32}{
      1/4/q_1/\unk, 2/3/q_2/\unk,
      3/2/q_3/\unk, 4/1/q_4/\unk
    }{}{}{}
  \end{array}
\]
For an unconditional gate, we simply permute the face-down cards.
For an input-controlled gate, we must also hide
whether we applied the permutation.

\subsection{Implementing input-controlled gates}
\label{sec:ctrl}

To implement $G^c$, we must apply $\pi_G$ from Table~\ref{tab:perms}
if and only if $c=1$.
The control bit $c$ must remain secret.
Let $A$ and $B$ be two piles with the same number of face-down cards.
We use Nuida's \emph{oblivious exchange} protocol
$\mathsf{OExc}_{\mathrm{Dup}}$~\cite[Section~3]{nuida},
which preserves the commitment to the control bit.
It swaps the piles if and only if $c=1$, without revealing $c$.
\[
  (A,B)\ \longmapsto\ \begin{cases}
    (A,B) & (c=0), \\
    (B,A) & (c=1).
  \end{cases}
\]
Let $q_1,q_2,q_3,q_4$ denote the four cards encoding the state,
from left to right.

Since $\pi_H=(1\,2)$, we implement $H^c$
by performing an oblivious exchange on $A=(q_1)$ and $B=(q_2)$.
For $c=0$, the final order is unchanged.
The diagram shows the case $c=1$.
\[
  \scalebox{1.16}{$\displaystyle \GateRoute{H}{1234}{2134}$}
\]
Since $\pi_Z=(1\,3)(2\,4)$, we implement $Z^c$
by performing an oblivious exchange on $A=(q_1,q_2)$ and $B=(q_3,q_4)$.
The diagram shows the case $c=1$.
\[
  \scalebox{1.16}{$\displaystyle \GateRoute{Z}{1234}{3412}$}
\]
\Needspace{23\baselineskip}
For $X^c$, we need the identity permutation if $c=0$
and the reversal $\pi_X=(1\,4)(2\,3)$ if $c=1$.
First, we swap the cards in positions 3 and 4.
We then perform an oblivious exchange on $A=(q_1,q_2)$ and $B=(q_4,q_3)$.
Finally, we swap the cards now in positions 3 and 4.
\[
  \scalebox{1.16}{$\displaystyle
    \GatePath{0}{1234}{1243}{1243}{1234}
    \qquad \GateStages \qquad
    \GatePath{1}{1234}{1243}{4312}{4321}
  $}
\]
Thus, a single oblivious exchange suffices for each input-controlled gate.

\paragraph*{Performing an oblivious exchange.}
We call the two cards forming $[c]$ the \emph{control pair}.
Prepare two additional cards as a commitment to 0.
We call them the \emph{auxiliary pair}.
The subscripts $\lhs$ and $\rhs$ identify the left and right cards of each pair.

The diagrams and position numbers refer to the eight-card case,
with $A=(a_1,a_2)$ and $B=(b_1,b_2)$.
For $H^c$, omit $a_2$ and $b_2$ and follow the same steps with six cards.

\CardStep{
  \textbf{Step 1.}\enspace
  Place $c_{\lhs}$ and $0_{\lhs}$, in that order,
  before $A$ to form the left pile.
  Place $c_{\rhs}$ and $0_{\rhs}$, in that order,
  before $B$ to form the right pile.
  The thick line in the bottom row separates the piles.
}{
  \CardPerm{36}{
    1/1/c_{\lhs}/\unk, 2/5/c_{\rhs}/\unk,
    3/3/a_1/\unk,      4/4/a_2/\unk,
    5/7/b_1/\unk,      6/8/b_2/\unk,
    7/2/0_{\lhs}/\unk, 8/6/0_{\rhs}/\unk
  }{}{4}{}
}

\medskip\noindent
\textbf{Step 2.}\enspace
Shuffle the two piles using an RBC.
They stay in place if $r=0$ and change places if $r=1$.
Each case occurs with probability $1/2$.
\[
  \MapBlock{No swap}{
    $\fc{c_{\lhs}}\fc{0_{\lhs}}\fc{a_1}\fc{a_2}
     \csplit
     \fc{c_{\rhs}}\fc{0_{\rhs}}\fc{b_1}\fc{b_2}$
  }
  \qquad\qquad
  \MapBlock{Swap}{
    $\fc{c_{\rhs}}\fc{0_{\rhs}}\fc{b_1}\fc{b_2}
     \csplit
     \fc{c_{\lhs}}\fc{0_{\lhs}}\fc{a_1}\fc{a_2}$
  }
\]

\Needspace{18\baselineskip}
\smallskip\noindent
\textbf{Step 3.}\enspace
Number the cards from left to right.
Turn over only the first card of each pile (cards 1 and 5 in the diagram).
Let $t$ be the bit encoded by these cards, read from left to right.
Thus $t=0$ for \clubheart\ and $t=1$ for \heartclub.
Apply the following \emph{correction}.
If $t=1$, swap the piles, including the face-up cards.
If $t=0$, leave the piles in place.
\[
  \MapBlock{$t=0$ (\clubheart)\quad No swap}{
    \CardPerm{34}{
      1/1/1/\BC, 2/2/2/\unk, 3/3/3/\unk, 4/4/4/\unk,
      5/5/5/\RC, 6/6/6/\unk, 7/7/7/\unk, 8/8/8/\unk
    }{4}{4}{}
  }
  \qquad\quad
  \MapBlock{$t=1$ (\heartclub)\quad Swap}{
    \CardPerm{34}{
      1/5/1/\RC, 2/6/2/\unk, 3/7/3/\unk, 4/8/4/\unk,
      5/1/5/\BC, 6/2/6/\unk, 7/3/7/\unk, 8/4/8/\unk
    }{4}{4}{}
  }
\]
After the correction, the left pile starts
with \clubmark\ and the right pile with \heartmark.
Turn both cards face down again.

\CardStep{
  \textbf{Step 4.}\enspace
  Renumber the cards from left to right.
  Take the second card of each pile, left pile first, to form $[c]$.
  Take the first card of each pile in the same order to form $[0]$.
  The remaining cards in the left and right piles
  form $A'$ and $B'$, respectively.
  Preserve the order within each pile.
}{
  \CardPerm{38}{
    1/7/1/\unk, 2/1/2/\unk, 3/3/3/\unk, 4/4/4/\unk,
    5/8/5/\unk, 6/2/6/\unk, 7/5/7/\unk, 8/6/8/\unk
  }{4}{}{
    \OutputGroups{1.5/{[c]}, 3.5/{A'}, 5.5/{B'}, 7.5/{[0]}}
  }
}

\subsection{Simulating measurement}
\label{sec:read}

Let $\ket{\psi}$ be the state just before measurement.
Given $E(\ket{\psi})$, we produce a commitment $[M]$ to a bit $M$.
The bit has the same distribution as the outcome
of measuring $\ket{\psi}$ in the computational basis.

Write $E(\ket{\psi})=[u][v]$.
By Section~\ref{sec:representation},
it suffices to choose one of these two pairs uniformly at random.
We apply a single RBC to the two pairs and return the pair on the left.
\[
  \cardcommit{u}\csplit\cardcommit{v}
  \quad\xrightarrow{\ \mathrm{RBC}\ }\quad
  \begin{cases}
    [u][v] & (r=0), \\
    [v][u] & (r=1).
  \end{cases}
\]
The output is $[u]$ if $r=0$ and $[v]$ if $r=1$.
Since $r$ is uniform on $\{0,1\}$, we have
\[
  \Pr\nolimits_{\ket{\psi}}[M = 1]
    = \frac{u+v}{2}
    = \begin{cases}
        0   & (\ket{\psi} = \ket0), \\
        1   & (\ket{\psi} = \ket1), \\
        1/2 & (\ket{\psi} \in \{\ket+,\ket-\}).
      \end{cases}
\]

\Needspace{14\baselineskip}
\subsection{From a quantum circuit to a card-based protocol}

Consider a circuit of the form specified in Section~\ref{sec:quantum}.
We combine the gate and measurement procedures
to obtain a card-based protocol that preserves all input commitments.

Fix an input $\xinput=(x_1,\ldots,x_n)$.
Let $M$ be a bit with the same distribution as the outcome
of the measurement on this input.
The protocol implements the following transformation.
\[
  [x_1]\cdots[x_n] \quad\longrightarrow\quad
  [x_1]\cdots[x_n]\, [M].
\]
Start with the $n$ input commitments and three commitments to 0.
Two of them encode the initial state $\ket0$, as shown in Table~\ref{tab:codes}.
The third serves as the auxiliary pair for the oblivious exchange
in Section~\ref{sec:ctrl}.
The initial arrangement is
\[
  \underbrace{[x_1]\cdots[x_n]}_{\text{input}}\quad
  \underbrace{[0][0]}_{\text{state}}\quad
  \underbrace{[0]}_{\text{auxiliary pair}}.
\]
Process $A_1,\ldots,A_\ell$ in order.
For an unconditional gate $A_j=G$, apply $\pi_G$ from Table~\ref{tab:perms}
to the four cards encoding the state.
For $A_j=G^{x_i}$, implement the gate as in Section~\ref{sec:ctrl}.
The oblivious exchange uses $[x_i]$ as the control pair
and returns commitments to $x_i$ and 0.
Both commitments can be reused for subsequent gates.

Set $\ket{\psi_0}=\ket0$.
For $1\le j\le\ell$, let $\ket{\psi_j}$ be the state after gate $A_j$.
By~\eqref{eq:gate} and the correctness of the oblivious exchange
in Section~\ref{sec:ctrl},
both types of gates update the encoding as follows.
\[
  E(\ket{\psi_{j-1}})\quad\longmapsto\quad
  E(A_j\ket{\psi_{j-1}}) = E(\ket{\psi_j}).
\]
By induction on $j$, the card sequence after the first $j$ gates is
\[
  [x_1]\cdots[x_n]\quad E(\ket{\psi_j})\quad[0]
  \qquad (0\le j\le\ell).
\]
Finally, apply the measurement procedure of Section~\ref{sec:read}
to $E(\ket{\psi_\ell})$.
This yields the commitment $[M]$ and preserves all input commitments.

We now consider the security of the protocol.
We turn over cards only in Step~3 of the oblivious exchange
in Section~\ref{sec:ctrl}.
By the security of the oblivious exchange,
\clubheart\ and \heartclub\ are equally likely for every input.
The revealed sequences are mutually independent.
Thus, observing these sequences reveals no information about the inputs.

For any fixed input, the distribution of $M$ does not depend on
the card sequences revealed earlier (see Section~\ref{sec:read}).
Since no cards are turned over during measurement,
this step reveals no additional information about $M$.

The protocol uses $2n$ cards for the inputs, four to encode the quantum state,
and two for the auxiliary pair.
This gives a total of $2n+6$ cards.
Let $C$ be the number of input-controlled gates.
Each such gate requires one RBC.
The measurement requires at most one more RBC.
Thus, the protocol uses at most $C+1$ RBCs.

In particular, suppose that the state just before measurement is
$\ket{f(\xinput)}$ for every input $\xinput$,
where $f$ is a Boolean function.
By Table~\ref{tab:codes}, we have
\[
  E(\ket{f(\xinput)}) = [f(\xinput)][f(\xinput)].
\]
Returning either pair unchanged gives a committed-format protocol
that computes $f$ and preserves all input commitments.

\Needspace{14\baselineskip}
\subsection{An example of single-qubit interference}

Alice and Bob hold secret bits $x$ and $y$, respectively.
We apply $H$, $Z^x$, and $H^y$ in this order to $\ket0$
and then measure the qubit in the computational basis.
Alice's bit determines the relative phase after the first two gates.
\[
  Z^xH\ket0 = \frac{\ket0+(-1)^x\ket1}{\sqrt2} = H\ket x.
\]
If $y=0$, the two outcomes are equally likely.
If $y=1$, applying $H$ again gives $H^2\ket x=\ket x$.

\begingroup
  \setlength{\abovedisplayskip}{6pt}
  \setlength{\belowdisplayskip}{6pt}
  \setlength{\abovedisplayshortskip}{4pt}
  \setlength{\belowdisplayshortskip}{4pt}

  \par\medskip\noindent
  \begin{minipage}{.475\linewidth}
    \textbf{Step 1. Prepare the cards.}\enspace
    Alice places $[x]$ on the table and Bob places $[y]$ next to it.
    They prepare three commitments to $0$.
    The first two encode $\ket0$ and the third serves as the auxiliary pair.

    \medskip\noindent
    \textbf{Step 2. Apply $H$.}\enspace
    Number the four cards encoding the state from left to right.
    Swap cards 1 and 2 to obtain $E(\ket+)=[1][0]$.
  \end{minipage}\hfill
  \begin{minipage}{.51\linewidth}
    \centering
    \CardPerm{32}{
      1/1/x_{\lhs}/\unk, 2/2/x_{\rhs}/\unk,
      3/3/y_{\lhs}/\unk, 4/4/y_{\rhs}/\unk,
      5/6/1/\unk,        6/5/2/\unk,
      7/7/3/\unk,        8/8/4/\unk,
      9/9/0_{\lhs}/\unk, 10/10/0_{\rhs}/\unk
    }{}{}{
      \OutputGroups{1.5/{[x]}, 3.5/{[y]}, 5.5/{[1]}, 7.5/{[0]}, 9.5/{[0]}}
    }
  \end{minipage}\par

  \CardStep{
    \textbf{Step 3. Apply $Z^x$.}\enspace
    Set aside Bob's commitment $[y]$.
    Use $[x]$ as the control pair for the oblivious exchange
    in Section~\ref{sec:ctrl}.
    Let $q_1,q_2,q_3,q_4$ denote the four cards now encoding $\ket+$,
    from left to right.
    Form two piles of four cards as shown.
  }{
    \CardPerm{34}{
      1/1/x_{\lhs}/\unk, 2/5/x_{\rhs}/\unk,
      3/3/q_1/\unk,      4/4/q_2/\unk,
      5/7/q_3/\unk,      6/8/q_4/\unk,
      7/2/0_{\lhs}/\unk, 8/6/0_{\rhs}/\unk
    }{}{4}{}
  }

  \medskip\noindent
  Shuffle the piles using an RBC.
  Turn over only cards 1 and 5, counting from the left.
  Swap the piles, including the face-up cards,
  if and only if these cards show \heartclub.
  \[
    \MapBlock{\clubheart\quad No swap}{
      \CardPerm{29}{
        1/1/1/\BC, 2/2/2/\unk, 3/3/3/\unk, 4/4/4/\unk,
        5/5/5/\RC, 6/6/6/\unk, 7/7/7/\unk, 8/8/8/\unk
      }{4}{4}{}
    }
    \qquad\qquad
    \MapBlock{\heartclub\quad Swap}{
      \CardPerm{29}{
        1/5/1/\RC, 2/6/2/\unk, 3/7/3/\unk, 4/8/4/\unk,
        5/1/5/\BC, 6/2/6/\unk, 7/3/7/\unk, 8/4/8/\unk
      }{4}{4}{}
    }
  \]
  \CardStep{
    Turn both cards face down again and renumber the cards from left to right.
    Take cards 2 and 6 to form $[x]$ and cards 1 and 5 to form $[0]$.
    Cards 3 and 4 form the left pair $L$ of the state.
    Cards 7 and 8 form the right pair $R$.
  }{
    \CardPerm{34}{
      1/7/1/\unk, 2/1/2/\unk, 3/3/3/\unk, 4/4/4/\unk,
      5/8/5/\unk, 6/2/6/\unk, 7/5/7/\unk, 8/6/8/\unk
    }{4}{}{
      \OutputGroups{1.5/{[x]}, 3.5/{L}, 5.5/{R}, 7.5/{[0]}}
    }
  }

  \medskip\noindent
  The two pairs encoding $\ket+$ change places if and only if $x=1$.
  Thus $L=[1\oplus x]$ and $R=[x]$.

  \newpage

  \CardStep{
    \textbf{Step 4. Apply $H^y$.}\enspace
    Set aside Alice's commitment and the right pair $R$.
    Use Bob's commitment $[y]$ as the control pair.
    Let $\ell_1$ and $\ell_2$ denote the two cards of $L$, from left to right.
    Form two piles of three cards using $[y]$, $L$,
    and the auxiliary pair returned in Step~3.
  }{
    \CardPerm{35}{
      1/1/y_{\lhs}/\unk, 2/4/y_{\rhs}/\unk,
      3/3/\ell_1/\unk,   4/6/\ell_2/\unk,
      5/2/0_{\lhs}/\unk, 6/5/0_{\rhs}/\unk
    }{}{3}{}
  }

  \medskip\noindent
  Shuffle the piles using an RBC.
  This time, turn over only cards 1 and 4.
  As in Step~3, swap the piles if and only if these cards show \heartclub.
  \[
    \MapBlock{\clubheart\quad No swap}{
      \CardPerm{32}{
        1/1/1/\BC, 2/2/2/\unk, 3/3/3/\unk,
        4/4/4/\RC, 5/5/5/\unk, 6/6/6/\unk
      }{3}{3}{}
    }
    \qquad\qquad
    \MapBlock{\heartclub\quad Swap}{
      \CardPerm{32}{
        1/4/1/\RC, 2/5/2/\unk, 3/6/3/\unk,
        4/1/4/\BC, 5/2/5/\unk, 6/3/6/\unk
      }{3}{3}{}
    }
  \]
  \CardStep{
    Turn both cards face down again and renumber the cards from left to right.
    Take cards 2 and 5 to form $[y]$ and cards 1 and 4 to form $[0]$.
    Cards 3 and 6, in this order, form the new left pair $L'$.
  }{
    \CardPerm{35}{
      1/5/1/\unk, 2/1/2/\unk, 3/3/3/\unk,
      4/6/4/\unk, 5/2/5/\unk, 6/4/6/\unk
    }{3}{}{
      \OutputGroups{1.5/{[y]}, 3.5/{L'}, 5.5/{[0]}}
    }
  }

  \medskip\noindent
  The exchange reverses the order of the cards in $L$ if and only if $y=1$.
  Place $L'$ to the left of $R$.
  The four cards now encode $H^yZ^xH\ket0$.
  \[
    \underbrace{\cardcommit{1\oplus x}}_{L}\qquad
    \underbrace{\cardcommit{x}}_{R}
    \quad\xrightarrow{\quad H^y\quad}\quad
    \underbrace{\cardcommit{1\oplus x\oplus y}}_{L'}\qquad
    \underbrace{\cardcommit{x}}_{R}
  \]

  \medskip\noindent
  \textbf{Step 5. Simulate the measurement.}\enspace
  Apply an RBC to $L'$ and $R$ as in Section~\ref{sec:read}.
  Return the pair on the left as $[M]$.
  Do not turn over any cards.
  \[
    \MapBlock{No swap ($r=0$)}{
      $\cardcommit{L'}\csplit\cardcommit{R}
       \;\longrightarrow\; [M] = [1\oplus x\oplus y]$
    }
    \qquad\quad
    \MapBlock{Swap ($r=1$)}{
      $\cardcommit{R}\csplit\cardcommit{L'}
       \;\longrightarrow\; [M] = [x]$
    }
  \]
  If $y=0$, the pairs encode different bits, so $M$ is uniform on $\{0,1\}$.
  If $y=1$, both pairs encode $x$, so $M=x$ with probability $1$.

  For $x=y=1$, either pair gives $[1]$.
  The diagram shows the faces of the four cards encoding the state.
  These cards remain face down throughout the protocol.
  \[
    \wz\gap\wz
    \xrightarrow{\ H\ } \wo\gap\wz
    \xrightarrow{\ Z\ } \wz\gap\wo
    \xrightarrow{\ H\ } \wo\gap\wo.
  \]
  The protocol preserves both input commitments and uses ten cards and three RBCs.
\endgroup

\Needspace{12\baselineskip}
\section{Conclusion}

We have shown how to construct quantum card-based protocols
from a class of single-qubit circuits controlled by classical inputs.
Our construction uses an ordinary two-colored deck.

We encode each of the four quantum states that arise during the computation
with two pairs of cards.
The order of the pairs distinguishes states that differ only in relative phase.
With this encoding, we implement quantum gates by permuting the cards.
We use an oblivious exchange to implement each input-controlled gate
while keeping the inputs secret.
To simulate measurement, we choose one of the two pairs uniformly at random.
The selected pair is a commitment to a bit.
This bit has the same distribution as the outcome of measuring the qubit
in the computational basis.

Our proposed protocol preserves all input commitments.
For $n$ input bits and $C$ input-controlled gates, it uses $2n+6$ cards
and at most $C+1$ RBCs.

\paragraph*{Acknowledgements.}
{\small
  The author thanks Koji Nuida for valuable comments
  on an earlier version of this paper.
  This work was supported by JSPS KAKENHI Grant Number~JP24K17281.\par
}


\begin{thebibliography}{99}
  \raggedright

  \Needspace{3.1\baselineskip}
  \bibitem{boer}
    B.~den Boer.
    More efficient match-making and satisfiability: The five card trick.
    In \emph{EUROCRYPT '89}, LNCS 434, pp.~208--217, Springer, 1990.
    \doi{10.1007/3-540-46885-4_23}.

  \Needspace{3.1\baselineskip}
  \bibitem{ms}
    T.~Mizuki and H.~Sone.
    Six-card secure AND and four-card secure XOR.
    In \emph{Frontiers in Algorithmics, FAW 2009},
    LNCS 5598, pp.~358--369, Springer, 2009.
    \doi{10.1007/978-3-642-02270-8_36}.

  \Needspace{3.1\baselineskip}
  \bibitem{cosq}
    A.~Cosentino, R.~Kothari, and A.~Paetznick.
    Dequantizing read-once quantum formulas.
    In \emph{TQC 2013}, LIPIcs 22, pp.~80--92, 2013.
    \doi{10.4230/LIPIcs.TQC.2013.80}.

  \Needspace{3.1\baselineskip}
  \bibitem{kawachi}
    A.~Kawachi and Y.~Nishikubo.
    Private quantum signal processing.
    \emph{IEICE Transactions on Fundamentals}, E108-A(9), 1105--1113, 2025.
    \doi{10.1587/transfun.2024DMP0017}.

  \Needspace{3.1\baselineskip}
  \bibitem{formal}
    T.~Mizuki and H.~Shizuya.
    A formalization of card-based cryptographic protocols via abstract machine.
    \emph{International Journal of Information Security}, 13(1), 15--23, 2014.
    \doi{10.1007/s10207-013-0219-4}.

  \Needspace{3.1\baselineskip}
  \bibitem{model}
    T.~Mizuki and H.~Shizuya.
    Computational model of card-based cryptographic protocols and its applications.
    \emph{IEICE Transactions on Fundamentals}, E100-A(1), 3--11, 2017.
    \doi{10.1587/transfun.E100.A.3}.

  \Needspace{3.1\baselineskip}
  \bibitem{ueda}
    I.~Ueda, A.~Nishimura, Y.~Hayashi, T.~Mizuki, and H.~Sone.
    How to implement a random bisection cut.
    In \emph{Theory and Practice of Natural Computing, TPNC 2016},
    LNCS 10071, pp.~58--69, Springer, 2016.
    \doi{10.1007/978-3-319-49001-4_5}.

  \Needspace{3.1\baselineskip}
  \bibitem{nuida}
    K.~Nuida.
    Card-based protocol counting connected components of graphs.
    \emph{New Generation Computing}, 43, Article~18, 2025.
    \doi{10.1007/s00354-025-00304-6}.
    \href{https://eprint.iacr.org/2025/924}{ePrint~2025/924}.
\end{thebibliography}
\end{document}